\documentclass[11pt,a4paper]{article}
\usepackage[margin=2.5cm]{geometry}
\usepackage[T1]{fontenc}
\usepackage{lmodern}
\usepackage{amsmath,amssymb,amsthm,mathtools}
\usepackage{booktabs,tabularx,array}
\usepackage{tikz}
\usepackage[hidelinks]{hyperref}

\newtheorem{theorem}{Theorem}[section]
\newtheorem{proposition}[theorem]{Proposition}
\newtheorem{lemma}[theorem]{Lemma}
\newtheorem{corollary}[theorem]{Corollary}
\theoremstyle{definition}
\newtheorem{definition}[theorem]{Definition}
\theoremstyle{remark}
\newtheorem{remark}[theorem]{Remark}

\newcommand{\R}{\mathbb{R}}
\newcommand{\grad}{\nabla f}
\newcommand{\Hs}{\nabla^2 f}
\newcommand{\Mb}{\mathcal{M}_b}
\newcommand{\ip}[2]{\langle #1,#2\rangle}
\newcommand{\Smu}{\mathcal{S}_{\mu,L}}
\newcommand{\Fmu}{\mathcal{F}_{\mu,L}}

\title{Geometric and Dynamical Foundations of Nesterov's\\ Acceleration in Optimization}
\author{ Rachit Mehra \footnote{Project Lead, TenneT Offshore GmBH, Germany \{rachit.mehra\}@tennet.eu} \and Amol Yerudkar \footnote{Associate Professor, School of Computer Science and Technology, Zhejiang Normal University, China} \and Navdeep Singh \footnote{IGI Research Chair Professor, $E-MC^2$ Lab, VJTI, Mumbai, India}}
\date{}

\begin{document}
\maketitle

\begin{abstract}
We give a continuous-time geometric account of Nesterov's accelerated gradient method on $L$-smooth, $\mu$-strongly convex functions, organised in three steps. \emph{Resonance}: critical damping of Newton's equation with friction makes every mode decay at a common rate, which we call dynamic whitening, and produces the Heavy Ball ODE. In that ODE the gradient sits in the momentum channel, and the Lie bracket of the position and momentum fields leaves their span, so neither channel is a closed subsystem. \emph{Dressing}: a forced change of velocity coordinate moves the gradient into the position channel. We prove that a member of the Hessian-damped family admits such a decoupling exactly when its force coefficient is tied to its friction and Hessian gain, and we derive the same equation as the unique feedback that renders the gradient-flow graph a Normally Attracting Invariant Manifold (NAIM). Exact invariance costs acceleration: the dressed ODE has real spectrum and a stiffness ratio of at least the condition number. \emph{Reconstruction}: a position-only discretisation must read its velocity off the kinematic constraint of the dressed ODE. Doing so puts the gradient back into the momentum channel and, together with a gradient step taken from the base point at which the gradient is evaluated, gives Nesterov's recursion exactly; the momentum coefficient is the $(1,1)$ Pad\'e step of the dressed momentum equation. The modified equation of the recursion keeps the Hessian damping of the NAIM design, has slowest decay rate and a fixed stiffness ratio. A short final section explains why Heavy Ball, built from the same two fields, does not accelerate.
\end{abstract}

\tableofcontents

\section{Introduction}

Picture a long, narrow valley. Along its floor the ground slopes gently, with curvature $\mu$; across it the walls are steep, with curvature $L$. A ball rolled by gradient descent has to take steps no longer than about $1/L$ or it bounces from wall to wall, and with steps that short it creeps along the floor, removing only a fraction of about $1/\kappa$ of the remaining distance per step, where $\kappa=L/\mu$. Nesterov's method \cite{nesterov83,nesterov04} covers the same valley in a number of steps proportional to $\sqrt\kappa$. For $\kappa=10^4$ that is roughly the difference between ten thousand steps and one hundred.

The method itself is two lines:
\begin{equation}\label{eq:nag}
y_k = x_k+\beta(x_k-x_{k-1}),\qquad x_{k+1}=y_k-\frac1L\grad(y_k),\qquad \beta=\frac{1-q}{1+q},\quad q=\sqrt{\mu/L}.
\end{equation}
The working of algorithm has been studied from many directions: estimate sequences \cite{nesterov04}, ODE limits \cite{sbc,sdjs}, Lyapunov and variational arguments \cite{wrj}, and dynamical-systems views \cite{mj}. This paper offers a geometric reading. Its premise is that three different things happen in \eqref{eq:nag}, and that most of the confusion around acceleration comes from running them together.

\emph{Resonance.} A ball with mass and friction, tuned so that the softest direction of the valley is critically damped, decays at the same rate $\sqrt\mu$ in every direction. The stiff directions oscillate, but their envelopes shrink no more slowly than the soft one. This is where the speed comes from.

\emph{Dressing.} The equation that produces resonance (Newton's equation with friction, the Heavy Ball ODE) has the gradient acting as a force on the velocity. One can change the velocity coordinate so that the gradient acts on position instead. This exposes a surface in phase space on which the motion is ordinary gradient flow and towards which everything else is attracted. It is a normally attracting invariant manifold, and it tells us how to write the algorithm. Motion on it is slow, so it cannot be where acceleration lives.

\emph{Reconstruction.} An algorithm that stores only positions has to infer its velocity from them. Inferring it from the kinematic relation of the dressed system puts the gradient back into the velocity, keeps the iterates off the slow surface, and restores resonant dynamics. The gradient step, taken from the point where the gradient is evaluated, completes the method.

In short, the manifold tells us how to write the algorithm, resonance is why it is fast, and reconstruction is what lets an algorithm written in manifold coordinates move with resonant dynamics. Appendix~\ref{app:gist} gives the whole argument in brief for readers who want the outline before the proofs.

\subsection{Contributions}
The contributions are listed as follows. (i) A forced-dressing theorem: a member of the Hessian-damped family admits a velocity coordinate whose dynamics close on themselves exactly when its force coefficient is tied to its friction and Hessian gain, and the coordinate is then determined (Section~\ref{sec:dress}). (ii) A control-theoretic derivation of the same equation as the unique invariance-enforcing feedback for the gradient-flow graph, with its two terms identified as Utkin's equivalent control and an attracting law (Section~\ref{sec:control}). (iii) A proof that exact invariance and acceleration are incompatible inside the family (Section~\ref{sec:price}). (iv) A derivation of \eqref{eq:nag} from the kinematic constraint of the dressed ODE, with the base-point condition under which the gradient step is a step along the manifold (Sections~\ref{sec:recon}--\ref{sec:retract}); the momentum coefficient $\beta$ is obtained there as a Pad\'e step on the momentum channel (Appendix~\ref{app:pade}). (v) An identification of what survives from the manifold design in the modified equation of \eqref{eq:nag}, the spectrum of that equation, and what is missing in Heavy Ball (Sections~\ref{sec:look}--\ref{sec:hb}).

We restrict throughout to the strongly convex class. The convex case, in which the friction becomes $3/t$, will be treated separately. This paper builds on \cite{mehra}.

\subsection{Setting}
Let $\Smu$ denote the class of $C^2$ functions $f:\R^n\to\R$ with $\mu I\preceq\Hs(x)\preceq LI$ for all $x$, minimiser $x^\star$, minimum $f^\star$, and $e=x-x^\star$. Write $\kappa=L/\mu$, $q=\sqrt{\mu/L}=\kappa^{-1/2}$ and $\beta=C(q)$, where $C(z)=(1-z)/(1+z)$ is the Cayley map. We also write $\Fmu\supset\Smu$ for the usual class of $\mu$-strongly convex functions with $L$-Lipschitz gradient, which need not be twice differentiable. The geometric constructions below use the Hessian and are stated on $\Smu$; the convergence results quoted from the literature are stated on $\Fmu$.

All continuous dynamics in this paper belong to the Hessian-damped family
\begin{equation}\label{eq:family}
\ddot x+2a\dot x+b\,\Hs(x)\dot x+c\,\grad(x)=0,\qquad a>0,\ b\ge0,\ c>0.
\end{equation}
On a quadratic, the eigenspace of an eigenvalue $\lambda\in[\mu,L]$ carries the characteristic polynomial $p_\lambda(s)=s^2+(2a+b\lambda)s+c\lambda$. Three members organise the paper.
\begin{itemize}
\item[(HB)] $b=0$, $c=1$, $a=\sqrt\mu$: Newton's equation with friction, the Heavy Ball ODE \cite{polyak}.
\item[(B)] $c=2ab$ with $b>0$: the splitting-compatible ODE. These are the only members with an exactly decoupling velocity (Theorem~\ref{thm:dress}). When gains are specified we take $a=\sqrt\mu$, $b=1/\sqrt L$.
\item[(A)] $a=\sqrt\mu$, $b=1/\sqrt L$, $c=1+q$: the high-resolution ODE of \cite{sdjs}, and the modified equation of \eqref{eq:nag} (to $O(h^2)$, with real-time step $h=1/\sqrt L$; see Remark~\ref{rem:h}).
\end{itemize}

\paragraph{Measuring acceleration in continuous time.} The substitution $x(t)\mapsto x(\alpha t)$ multiplies every continuous rate by $\alpha$, so a decay rate alone says nothing about acceleration. The quantity that is invariant under time rescaling is the \emph{stiffness ratio}
\[
\varrho=\frac{\text{largest eigenvalue modulus of the linearised flow}}{\text{slowest decay rate}},
\]
taken over the spectrum $[\mu,L]$. An explicit discretisation needs steps $h\lesssim1/(\text{largest modulus})$ and then contracts by roughly $h\times(\text{slowest rate})$ per step, so $\varrho$ counts iterations. Gradient flow $\dot x=-\grad(x)$ has $\varrho=\kappa$. We call a flow \emph{accelerated} when $\varrho=O(\sqrt\kappa)$.

\section{Resonance}
\subsection{Critical damping and dynamic whitening}

Give the ball mass and friction $2a$:
\begin{equation}\label{eq:newton}
\ddot x+2a\dot x+\grad(x)=0.
\end{equation}
The first question is how large $a$ may be while a rate can still be certified for every $f\in\Smu$. Continuous-time rates are not intrinsic, and a spectral computation on quadratics says nothing about the whole class $\Smu$. To decide how much friction a flow may carry we use a \emph{certificate}: a function of the state that decays along every solution, for every $f$ in the class, using only class-wide inequalities. The natural candidate is Polyak's total energy, potential plus kinetic, with the velocity shifted by a multiple of the position error, $u=\dot x+ae$. The shift is what allows strong convexity to act on the cross term. A decay estimate for this energy bounds $f(x(t))-f^\star$ without reference to any eigenstructure, and the question ``how large can $a$ be'' becomes the positive semidefiniteness of a quadratic form in $(u,e)$. The expression is standard in the strongly convex literature \cite{sdjs, wrj, polyak}; we use it to fix the friction independently of the manifold construction of Section~\ref{sec:price}.

\begin{theorem}[Energy certificate]\label{thm:cert}
Let $f\in\Smu$ and let $x$ solve \eqref{eq:newton}. Put $u=\dot x+ae$ and $E=f(x)-f^\star+\frac12\|u\|^2$. Then
\begin{equation}\label{eq:cert}
\dot E+aE\le-\frac a2\bigl(\|u\|^2-2a\ip ue+\mu\|e\|^2\bigr).
\end{equation}
If $0<a\le\sqrt\mu$, the right-hand side is non-positive and $E(t)\le e^{-at}E(0)$.
\end{theorem}
\begin{proof}
From \eqref{eq:newton}, $\dot u=\ddot x+a\dot x=-a\dot x-\grad(x)$, and $\dot x=u-ae$. Hence
\[
\dot E=\ip{\grad}{u-ae}+\ip{u}{-a(u-ae)-\grad}=-a\ip{\grad}{e}-a\|u\|^2+a^2\ip ue.
\]
Adding $aE$ gives $\dot E+aE=a\bigl(f-f^\star-\ip{\grad}{e}\bigr)-\frac a2\|u\|^2+a^2\ip ue$. Strong convexity gives $f^\star\ge f+\ip{\grad}{x^\star-x}+\frac\mu2\|e\|^2$, so the first bracket is at most $-\frac\mu2\|e\|^2$, which is \eqref{eq:cert}. The quadratic form $\|u\|^2-2a\ip ue+\mu\|e\|^2$ is positive semidefinite exactly when $a^2\le\mu$.
\end{proof}

The certificate stops at $a=\sqrt\mu$. The next result shows that the limit is real: on the hardest quadratic, $a=\sqrt\mu$ is also the friction with the fastest decay.

\begin{proposition}[Optimal friction]\label{prop:optfric}
On $f=\frac\mu2\|x\|^2$ the solutions of \eqref{eq:newton} decay at the exponential rate
\[
\rho(a)=\begin{cases}a,& a\le\sqrt\mu,\\ a-\sqrt{a^2-\mu},& a>\sqrt\mu.\end{cases}
\]
Hence $\rho(a)\le\sqrt\mu$, with equality only at $a=\sqrt\mu$.
\end{proposition}
\begin{proof}
The roots of $s^2+2as+\mu$ are $-a\pm\sqrt{a^2-\mu}$. For $a<\sqrt\mu$ they are complex with real part $-a$; at $a=\sqrt\mu$ there is a double root $-\sqrt\mu$, and solutions are $(c_0+c_1t)e^{-\sqrt\mu t}$; for $a>\sqrt\mu$ the slower root is $-(a-\sqrt{a^2-\mu})$. On $a>\sqrt\mu$, $\rho'(a)=1-a/\sqrt{a^2-\mu}<0$, so $\rho$ decreases from $\sqrt\mu$.
\end{proof}

\begin{remark}[Two ways of counting the rate]\label{rem:count}
Theorem~\ref{thm:cert} bounds the energy, which is quadratic in the state, while Proposition~\ref{prop:optfric} gives the decay of the solution itself. On the quadratic $\frac\mu2\|x\|^2$ with $a=\sqrt\mu$ the solution decays like $(c_0+c_1t)e^{-\sqrt\mu t}$ and its energy like $t^2e^{-2\sqrt\mu t}$ (the polynomial factor comes from the double root), whereas the certificate guarantees $e^{-\sqrt\mu t}$ for the energy on all of $\Smu$. The class-wide certificate is thus a factor of two short, in the exponent, of what happens on quadratics. Both statements single out the same friction $a=\sqrt\mu$, and that is the only point we use.
\end{remark}

\begin{proposition}[Resonance]\label{prop:res}
With $a=\sqrt\mu$, the mode $\lambda=\mu$ of a quadratic is critically damped, and every mode $\lambda>\mu$ is underdamped with roots $-\sqrt\mu\pm i\sqrt{\lambda-\mu}$, of real part $-\sqrt\mu$ and modulus $\sqrt\lambda$. The stiffness ratio of \eqref{eq:newton} is $\sqrt L/\sqrt\mu=\sqrt\kappa$.
\end{proposition}

The real part of every root is $-\sqrt\mu$, whatever $\lambda$ is. We call this \emph{dynamic whitening}: the decay rate no longer sees the spectrum. The moduli scale as $\sqrt\lambda$ rather than $\lambda$, and that square root accounts for the whole reduction from $\kappa$ to $\sqrt\kappa$. With $a=\sqrt\mu$, \eqref{eq:newton} is (HB).

\subsection{Two defects of the Newtonian equation}\label{sec:defects}

Write (HB) as a first-order system on phase space $T\R^n\cong\R^n\times\R^n$ with $v=\dot x$, and split its vector field into a dissipative drift and a gradient force:
\begin{equation}\label{eq:split}
F=F_D+F_G,\qquad F_D(x,v)=(v,-2av),\qquad F_G(x,v)=(0,-\grad(x)).
\end{equation}
The splitting plays an important role. For a general $f$ the flow of \eqref{eq:split} has no closed form, so an algorithm cannot follow it exactly. The two pieces are simpler. The drift $F_D$ is linear and autonomous, and its flow is explicit. The force $F_G$ is a pure kick, $v\mapsto v-h\grad(x)$ at frozen $x$, and costs one gradient evaluation. Composing the two flows gives an implementable step with one gradient per iteration. This is the only way a method that uses gradients can be read as a discretisation of a second-order flow.

\emph{The gradient sits in the momentum channel.} $F_G$ changes only the velocity. Any composition of the flows of $F_D$ and $F_G$ therefore evaluates the gradient at the current position and feeds it into the velocity. Lie--Trotter splitting of \eqref{eq:split} with a velocity rebuilt from positions gives Polyak's Heavy Ball, $x_{k+1}=x_k+\beta(x_k-x_{k-1})-s\grad(x_k)$, with the gradient at $x_k$. Section~\ref{sec:hb} shows that this placement costs Heavy Ball its guarantee.

\emph{The channels do not close.} We use the convention $[X,Y]=DY\,X-DX\,Y$.

\begin{proposition}\label{prop:brHB}
For the Newtonian split,
\[
[F_D,F_G](x,v)=\bigl(\grad(x),\,-\Hs(x)v-2a\grad(x)\bigr).
\]
For $n\ge2$ this vector does not, in general, lie in $\operatorname{span}\{F_D,F_G\}$, so the distribution spanned by the two fields is not involutive.
\end{proposition}
\begin{proof}
$DF_G\,F_D=(0,-\Hs v)$ and $DF_D\,F_G=(-\grad,2a\grad)$; subtract. A vector of the span has position component $\alpha v$. The bracket has position component $\grad(x)$, which is not parallel to $v$ at a generic point of phase space once $n\ge2$.
\end{proof}

The bracket has components in both channels, and its momentum component mixes the Hessian with the gradient. Neither the position equation nor the velocity equation is a closed subsystem, and by Frobenius there is no foliation of phase space by two-dimensional surfaces tangent to both fields. The flows of $F_D$ and $F_G$ do not commute, and their failure to commute contaminates the momentum channel.

This raises a concrete question. Can the velocity coordinate be changed so that one channel closes on itself, with the gradient moved out of the momentum equation? The bracket itself cannot be made to vanish (Remark~\ref{rem:noint} below), but where it lives can be changed. That is the task of Part~II.

\section{Dressing}
\subsection{Forced dressing}\label{sec:dress}

\begin{definition}[Dressing]
For $\sigma\in C^1(\R^n;\R^n)$, the \emph{dressed velocity} is $v=\dot x+\sigma(x)$, and the dressing map is the diffeomorphism $\Phi_\sigma(x,\dot x)=(x,\dot x+\sigma(x))$ of $T\R^n$. Its Jacobian has off-diagonal block $D\sigma(x)$.
\end{definition}

We ask for a dressing in which the velocity obeys pure friction, $\dot v=-2av$, so that the momentum channel is a closed linear subsystem.

\begin{theorem}[Forced dressing]\label{thm:dress}
Along solutions of \eqref{eq:family},
\begin{equation}\label{eq:vdot}
\dot v=-2av+\bigl(D\sigma(x)-b\Hs(x)\bigr)\dot x+\bigl(2a\sigma(x)-c\grad(x)\bigr).
\end{equation}
For $f\in\Smu$, the identity $\dot v=-2av$ holds on all of phase space if and only if $\sigma=b\grad$ and $c=2ab$.
\end{theorem}
\begin{proof}
Differentiate $v=\dot x+\sigma(x)$ and substitute \eqref{eq:family}:
\[
\dot v=-2a\dot x-b\Hs\dot x-c\grad+D\sigma\,\dot x.
\]
Writing $-2a\dot x=-2av+2a\sigma$ gives \eqref{eq:vdot}. Since $(x,\dot x)$ ranges over all of $\R^n\times\R^n$, the identity $\dot v=-2av$ requires both brackets to vanish identically. The first gives $D\sigma=b\Hs$, so $\sigma=b\grad+k$ for a constant $k$. The second then reads $(2ab-c)\grad(x)+2ak=0$ for all $x$. At $x=x^\star$ the gradient vanishes, so $k=0$; at any other point $\grad(x)\ne0$, so $c=2ab$. The converse is immediate.
\end{proof}

Since $c>0$, the condition $c=2ab$ forces $b>0$. So the members (B) are the only members of \eqref{eq:family} with an exactly decoupling dressed velocity: for given friction $a$ and Hessian gain $b$ there is exactly one admissible force coefficient, and the dressing is forced. (HB) has $b=0$ and $c=1$ and admits none. In dressed coordinates (B) reads
\begin{equation}\label{eq:dressed}
\dot x=v-b\grad(x),\qquad \dot v=-2av.
\end{equation}
With $\sigma=b\grad$, the last term of \eqref{eq:vdot} is $(2ab-c)\grad$. It is the part of the gradient that stays in the momentum channel after dressing, and we call it the \emph{residue}. It vanishes for (B). For the dynamics the algorithm actually follows, (A), it equals $(q-1)\grad$ and is of order one.

The equivalence between \eqref{eq:dressed} and (B) holds in both directions, and with it the forced choice of the dressing gain.

\begin{proposition}\label{prop:gain}
Fix $a,b>0$. The second-order equation
\begin{equation}\label{eq:B}
\ddot x+b\Hs(x)\dot x+2a\dot x+2ab\grad(x)=0
\end{equation}
and the first-order system \eqref{eq:dressed} are equivalent. For the gain-$g$ dressing $v=\dot x+g\grad(x)$ along \eqref{eq:B},
\begin{equation}\label{eq:gain}
\dot v=(g-b)\bigl(\Hs(x)\dot x+2a\grad(x)\bigr)-2av,
\end{equation}
so $\dot v=-2av$ holds identically if and only if $g=b$.
\end{proposition}
\begin{proof}
Along \eqref{eq:B}, $\dot v=\ddot x+g\Hs\dot x=(g-b)\Hs\dot x-2a(\dot x+b\grad)$. Since $\dot x+b\grad=v-(g-b)\grad$, this is \eqref{eq:gain}. At $\dot x=0$ and $x\ne x^\star$ the bracket equals $2a\grad(x)\ne0$, so $g=b$ is necessary; it is clearly sufficient. Conversely, differentiating $\dot x=v-b\grad$ along \eqref{eq:dressed} gives $\ddot x=-2av-b\Hs\dot x$, and substituting $v=\dot x+b\grad$ returns \eqref{eq:B}.
\end{proof}

The right-hand side of \eqref{eq:dressed} now splits additively into a momentum field and a gradient field,
\begin{equation}\label{eq:split2}
F_m(x,v)=(v,-2av),\qquad F_g(x,v)=(-b\grad(x),0),
\end{equation}
and the gradient has moved from the momentum channel to the position channel.

\begin{proposition}\label{prop:brB}
$[F_m,F_g](x,v)=\bigl(-b\Hs(x)v,0\bigr)$.
\end{proposition}
\begin{proof}
$DF_g\,F_m=(-b\Hs v,0)$ and $DF_m\,F_g=(0,0)$, because $F_g$ has zero velocity component.
\end{proof}

\begin{remark}\label{rem:noint}
The bracket is still nonzero whenever $f$ has curvature, and for $n\ge2$ it still leaves the span of the two fields, so dressing does not make the pair integrable. No split with a gradient field of the form $(G(x),0)$ can make the fields commute: the bracket is then $(DG(x)v,0)$, which vanishes identically only for constant $G$. What dressing changes is the structure. In \eqref{eq:dressed} the momentum channel is closed (it is linear and autonomous), the system is a cascade, and the whole commutator sits in the position channel as the operator $S(x)=b\Hs(x)$ acting on the velocity. The same $S$ reappears as the tangent slope of the invariant manifold (Proposition~\ref{prop:naim}) and as the equivalent control of the design (Section~\ref{sec:control}).
\end{remark}

\subsection{Control derivation of the NAIM}\label{sec:control}

Theorem~\ref{thm:dress} starts from the family and asks which members decouple. The control view starts from a target manifold and asks for the feedback that makes it invariant and attracting.

Consider the double integrator
\begin{equation}\label{eq:di}
\dot x_1=x_2,\qquad \dot x_2=u,
\end{equation}
and the graph of the gradient-descent velocity field
\begin{equation}\label{eq:M0}
M_0=\{(x_1,x_2):x_2+b\grad(x_1)=0\},
\end{equation}
with off-manifold coordinate $z=x_2+b\grad(x_1)$. We want a state feedback $u=u(x_1,x_2)$ under which the off-manifold coordinate obeys $\dot z=-\rho z$ for a prescribed $\rho>0$. Then $M_0$ is invariant and $z(t)=e^{-\rho t}z(0)$ for every initial state.

On the iteration clock the natural gain is $b=1/L$, since one unit Euler step of the restricted flow is then the descent-lemma step. In real time the same manifold has $b=1/\sqrt L$ (Section~\ref{sec:clock}).

\begin{theorem}[Invariance-enforcing control law]\label{thm:control}
Let $f\in C^2$ and $\rho>0$. For \eqref{eq:di}, the feedback
\begin{equation}\label{eq:u}
u=\underbrace{-b\Hs(x_1)x_2}_{u_{\mathrm{eq}}}\ \underbrace{-\rho\bigl(x_2+b\grad(x_1)\bigr)}_{u_{\mathrm{att}}}
\end{equation}
is the unique feedback for which $\dot z=-\rho z$ holds on all of phase space. The closed loop is
\begin{equation}\label{eq:closed}
\ddot x_1+\bigl(\rho I+b\Hs(x_1)\bigr)\dot x_1+\rho b\,\grad(x_1)=0,
\end{equation}
which is (B) with $2a=\rho$. The manifold $M_0$ is exactly invariant, $z(t)=e^{-\rho t}z(0)$ along every solution, and the restricted dynamics is the gradient flow $\dot x_1=-b\grad(x_1)$.
\end{theorem}
\begin{proof}
Along \eqref{eq:di}, $\dot z=u+b\Hs(x_1)x_2$. Requiring $\dot z=-\rho z$ at every state determines $u=-b\Hs(x_1)x_2-\rho z$ uniquely. Substituting into $\ddot x_1=u$ and expanding $z$ gives \eqref{eq:closed}. Invariance and attraction follow from $\dot z=-\rho z$; equivalently $V=\frac12\|z\|^2$ satisfies $\dot V=-2\rho V$. On $z=0$ the first equation of \eqref{eq:di} reads $\dot x_1=-b\grad(x_1)$.
\end{proof}

The term $u_{\mathrm{eq}}=-b\Hs(x_1)x_2$ is Utkin's equivalent control \cite{utkin}: the acceleration that a trajectory already on $M_0$ needs in order to stay there. The manifold prescribes the velocity $x_2=-b\grad(x_1)$; as $x_1$ moves, the prescribed velocity changes at the rate $-b\Hs(x_1)\dot x_1$, and $u_{\mathrm{eq}}$ supplies exactly that. Hessian-driven damping \cite{aabr} is therefore the equivalent control of the gradient manifold. The same operator $S=b\Hs$ appears as the off-diagonal block of the dressing Jacobian, in the commutator of Proposition~\ref{prop:brB}, and as the slope of $M_0$.

The term $u_{\mathrm{att}}=-\rho z$ is the attracting law. It contains the friction $\rho x_2$ and a gradient force of coefficient $\rho b$. The Newtonian force $-\grad$ is not part of the design, and the gradient enters the force only through the off-manifold coordinate $z$. With $\rho=2\sqrt\mu$ and $b=1/\sqrt L$ the force coefficient is $2q$, against the unit coefficient of (HB). We shall see that the dynamics the algorithm actually follows restores the missing fraction $1-q$.

Given the target manifold and the rate, the feedback is unique and lands in \eqref{eq:family}. Theorem~\ref{thm:dress} is the converse inside that family. The manifold, the Hessian damping and the equation (B) are all determined by two choices, $M_0$ and $\rho$. The design does not determine $\rho$: every $\rho>0$ gives a NAIM. The value $\rho=2\sqrt\mu$ comes from Part~I, through Theorem~\ref{thm:cert} and Proposition~\ref{prop:optfric}. Whatever $\rho$ is, the controlled system is unaccelerated, because the design makes gradient flow the slow dynamics by construction.

The construction is an instance of immersion and invariance \cite{ao}. The target system is $\dot\xi=-b\grad(\xi)$, the immersion is $\pi(\xi)=(\xi,-b\grad(\xi))$ with image $M_0$, and the control renders the image invariant while driving the off-manifold coordinate to zero. Every step is exact and global; no linearisation and no persistence argument is needed. Seen this way, the central point is visible already at the design stage. An invariance-enforcing design reproduces its target system, so it cannot be faster than gradient descent, and acceleration has to come from somewhere else.

\subsection{The manifold and the price of exact invariance}\label{sec:price}

\begin{definition}[NAIM]
A submanifold $\mathcal M$ of phase space is a \emph{normally attracting invariant manifold} if it is invariant and there is a transverse coordinate $w$, vanishing exactly on $\mathcal M$, with $\|w(t)\|\le Ke^{-\gamma t}\|w(0)\|$ for some $K\ge1$, $\gamma>0$ and every solution.
\end{definition}

\begin{proposition}\label{prop:naim}
For (B), $\Mb=\{(x,\dot x):\dot x+b\grad(x)=0\}$ is the zero section of the dressed coordinates. It is exactly invariant, its induced flow is $\dot x=-b\grad(x)$, and $v(t)=e^{-2at}v(0)$. Hence $\Mb$ is a globally exponentially attracting NAIM with $K=1$ and $\gamma=2a$, and $\Mb=M_0$ with $\rho=2a$. Its tangent space at $(x,-b\grad(x))$ is the graph of $-S(x)=-b\Hs(x)$.
\end{proposition}
\begin{proof}
Immediate from \eqref{eq:dressed}. Differentiating the graph map $x\mapsto-b\grad(x)$ gives the tangent space.
\end{proof}

$\Mb$ is a graph over position space: the projection $(x,\dot x)\mapsto x$ is a diffeomorphism from $\Mb$ onto $\R^n$, and each position $x$ is the base point of exactly one point $(x,-b\grad(x))$ of the manifold. We use this identification in Section~\ref{sec:retract}.

The manifold is normally attracting at every condition number. Normal hyperbolicity in Fenichel's sense \cite{fenichel}, which asks normal contraction to dominate the tangential rates, is a stronger and conditional property.

\begin{proposition}[Conditional normal hyperbolicity]
On a quadratic the tangential rates along $\Mb$ are $b\lambda\in[b\mu,bL]$ and the normal rate is $2a$. The normal rate dominates the whole tangential spectrum if and only if $2a>bL$. With $a=\sqrt\mu$, $b=1/\sqrt L$ this means $\kappa<4$, the regime in which acceleration hardly matters.
\end{proposition}

The next result is the reason the paper does not end here.

\begin{proposition}[Price of exact invariance]\label{prop:price}
On a quadratic, the characteristic polynomial of (B) factors as $(s+2a)(s+b\lambda)$. The spectrum is real and the stiffness ratio satisfies $\varrho_B\ge\kappa$ for all $a,b>0$.
\end{proposition}
\begin{proof}
$s^2+(2a+b\lambda)s+2ab\lambda=(s+2a)(s+b\lambda)$. Over $\lambda\in[\mu,L]$ the largest modulus is at least $bL$ and the slowest rate is at most $b\mu$, so $\varrho_B\ge bL/(b\mu)=\kappa$.
\end{proof}

Inside \eqref{eq:family}, then, any ODE with an exact dressing has stiffness ratio at least $\kappa$. Exact decoupling excludes acceleration. The resonant structure of Part~I (complex spectrum with a common real part) and the exactly invariant structure of Part~II (real spectrum) belong to different equations. The resonant spectrum is real only at the floor $\lambda=\mu$, and even there the two do not agree: (HB) has the double root $-\sqrt\mu$, while (B) with $a=\sqrt\mu$, $b=1/\sqrt L$ has the roots $-2\sqrt\mu$ and $-q\sqrt\mu$. The manifold determines how the algorithm is written. It is not the dynamics the algorithm follows.

\section{Reconstruction}
\subsection{The iteration clock}\label{sec:clock}

Continuous-time rates are not intrinsic as the substitution $x(t)\mapsto x(\alpha t)$ multiplies every rate by $\alpha$. An algorithm has a step count and no real time, so we take one step as the unit of time. An explicit step must resolve the fastest motion, which for (B) gives $h=1/\sqrt L$ and the clock $\tau=\sqrt L\,t$. Set $a=\sqrt\mu$ and $b=1/\sqrt L$ in (B) and write $'=d/d\tau$. Then (B) becomes
\begin{equation}\label{eq:Btau}
x''+\Bigl(2qI+\frac1L\Hs(x)\Bigr)x'+\frac{2q}{L}\grad(x)=0,
\end{equation}
which is (B) with $a_\tau=q$, $b_\tau=1/L$ and $c_\tau=2a_\tau b_\tau$. On this clock the ODE parameters are the algorithm's coefficients namely the friction is $q$, the Hessian gain is $1/L$, and one Euler step of the restricted flow is the descent-lemma step. The dressed form is
\begin{equation}\label{eq:dtau}
x'=v-\frac1L\grad(x),\qquad v'=-2qv.
\end{equation}
We call the first equation the \emph{kinematic constraint} of (B) as it fixes how positions and the dressed velocity are related. On this clock $\Mb=\{x'+\frac1L\grad(x)=0\}$, and its restricted flow, stepped once by explicit Euler, is a gradient step of length $1/L$.

\subsection{From the kinematic constraint to the algorithm}\label{sec:recon}

We discretise \eqref{eq:dtau} with unit step by composing the two fields \eqref{eq:split2}.

\emph{Momentum substep.} The Cayley (trapezoidal) step of $v'=-2qv$ is $v\mapsto C(q)v=\beta v$; Appendix~\ref{app:pade} shows that this is the $(1,1)$ Pad\'e step of the exact decay $e^{-2q}$. The drift $x'=v$ is then taken with the updated velocity: $x\mapsto x+\beta v$.

\emph{Gradient substep.} The explicit Euler step of $x'=-\frac1L\grad(x)$ from the current point $y$ is $y\mapsto y-\frac1L\grad(y)$.

\emph{Velocity to carry forward.} After one momentum substep followed by one gradient substep from $(x_k,v_k)$,
\begin{equation}\label{eq:step}
y_k=x_k+\beta v_k,\qquad x_{k+1}=y_k-\frac1L\grad(y_k),
\end{equation}
and the step satisfies the discrete kinematic constraint exactly:
\begin{equation}\label{eq:dkc}
x_{k+1}-x_k=\beta v_k-\frac1L\grad(y_k).
\end{equation}
This is \eqref{eq:dtau} over one step, with dressed velocity $\beta v_k$ and the gradient evaluated at $y_k$. The method must now decide what velocity to use at the next step. There are two candidates.

The first is the dressed velocity propagated by its own equation, $v_{k+1}=\beta v_k$. It never sees the gradient, so $v_k=\beta^kv_0$ and \eqref{eq:step} becomes gradient descent perturbed by a geometrically vanishing drift. Propagation alone is unaccelerated: by Proposition~\ref{prop:price} it is a faithful discretisation of motion that relaxes onto $\Mb$.

The second is the velocity that a method storing only positions can actually measure, read off the kinematic constraint across the last step. With unit clock this is the reconstructed velocity
\begin{equation}\label{eq:recon}
v_{k+1}:=x_{k+1}-x_k=\beta v_k-\frac1L\grad(y_k).
\end{equation}
A third option, the dressed velocity of the iterate itself, $\zeta_k=(x_{k+1}-x_k)+\frac1L\grad(x_k)$ (see \eqref{eq:zeta}), can also be formed from stored positions, but it needs a second gradient, at $x_k$, in every iteration. Under the budget of one gradient per iteration that already motivated splitting in Section~\ref{sec:defects}, \eqref{eq:recon} is the only measurable velocity. In what follows, ``position-only'' means position-only storage together with this one-gradient budget.

\begin{theorem}[Reconstruction gives Nesterov's method]\label{thm:recon}
The composition momentum substep, gradient substep, reconstruction \eqref{eq:recon} is exactly \eqref{eq:nag}:
\[
y_k=x_k+\beta(x_k-x_{k-1}),\qquad x_{k+1}=y_k-\frac1L\grad(y_k).
\]
In the reconstructed velocity the gradient re-enters the momentum channel, $v_{k+1}=\beta v_k-\frac1L\grad(y_k)$.
\end{theorem}
\begin{proof}
Substitute $v_k=x_k-x_{k-1}$ into \eqref{eq:step}; \eqref{eq:recon} is \eqref{eq:dkc} read as an update for $v$. Appendix~\ref{app:pade} gives the derivation step by step, including where $\beta$ comes from and which of the choices involved are forced.
\end{proof}

Compare \eqref{eq:recon} with $v'=-2qv$. In the continuous dressed system the velocity is gradient-free, and that is what makes $\Mb$ invariant. The reconstructed velocity is the plain velocity $x'$, the left-hand side of the kinematic constraint, and it carries the gradient displacement of the last step. Carrying it forward therefore feeds the gradient into the momentum recursion at every step. This is the discrete counterpart of a nonzero residue in Theorem~\ref{thm:dress}, and Section~\ref{sec:look} computes the residue it produces. The gradient in the momentum channel was the first defect of the Newtonian equation in Section~\ref{sec:defects}. In Nesterov's method it comes back, forced by the kinematic constraint, but evaluated at $y_k$ rather than at $x_k$. Propagation without reconstruction is unaccelerated, reconstruction without look-ahead is Heavy Ball, and reconstruction with look-ahead is Nesterov's method.

\subsection{The gradient step as a retraction along the manifold}\label{sec:retract}

The gradient substep uses $\Mb$ as a reference graph. Under the identification of $\Mb$ with $\R^n$ by base points, the graph assigns to the base point $y_k$ exactly one velocity, $w_k=-\frac1L\grad(y_k)$, and the Euclidean retraction $R_y(w)=y+w$ at $y_k$ consumes exactly this velocity:
\[
x_{k+1}=R_{y_k}(w_k)=y_k-\frac1L\grad(y_k),\qquad (y_k,\,x_{k+1}-y_k)\in\Mb.
\]
We call this the \emph{base-point condition}: the velocity is read from the graph at the point where the step starts. It is what lets the descent lemma act,
\begin{equation}\label{eq:descent}
f(x_{k+1})\le f(y_k)-\frac1{2L}\|\grad(y_k)\|^2,
\end{equation}
because the step leaves from the same point at which the gradient is evaluated.

The iterate's own lifted state is a different matter. Its fibre coordinate is
\begin{equation}\label{eq:zeta}
\zeta_k=(x_{k+1}-x_k)+\frac1L\grad(x_k)=\beta v_k+\frac1L\bigl(\grad(x_k)-\grad(y_k)\bigr)=\beta\Bigl(I-\frac1LH_k\Bigr)v_k,
\end{equation}
where $H_k$ is the Hessian averaged over the segment $[x_k,y_k]$ (Lemma~\ref{lem:probe}). So $\zeta_k$ vanishes only if $\beta v_k=0$ or $v_k$ is an eigenvector of $H_k$ with eigenvalue $L$, and is nonzero otherwise. The step from $y_k$ lies on $\Mb$, and the step from $x_k$ in general does not. The two statements are consistent because they refer to different base points.

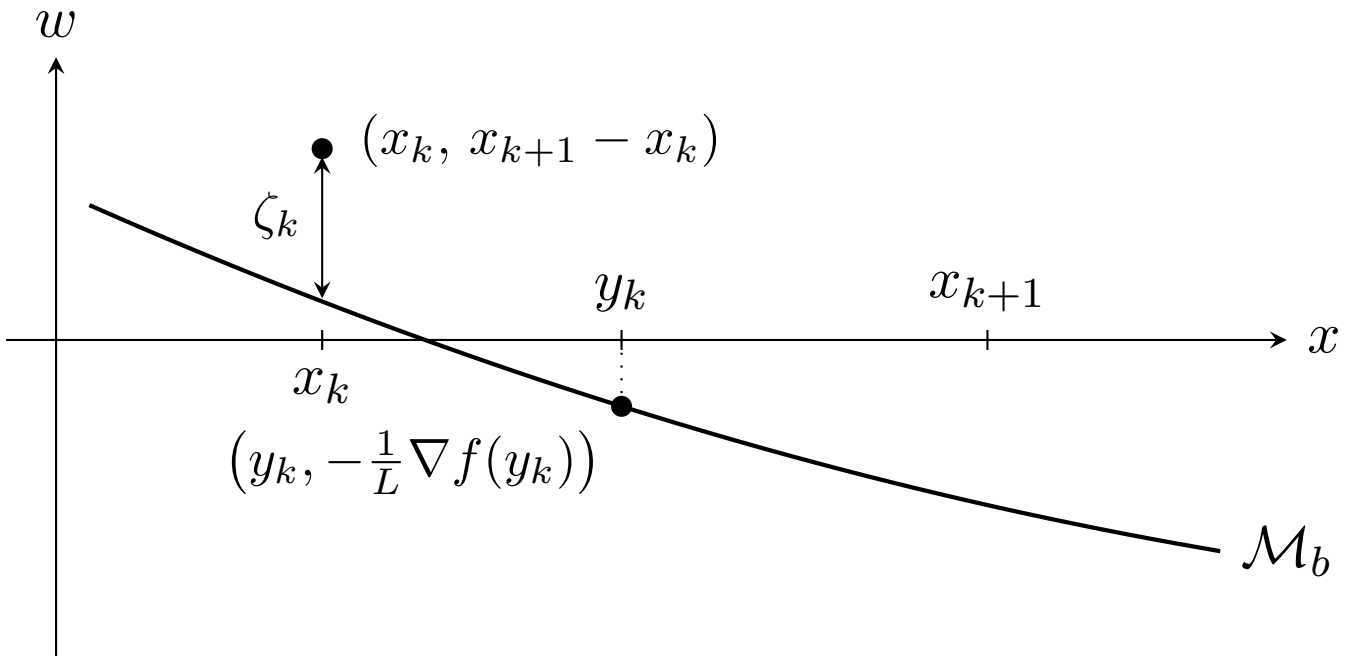
\begin{figure}[ht]
\centering
\begin{tikzpicture}[scale=1.1,>=stealth]
\draw[->] (-0.3,0)--(7.4,0) node[right]{$x$};
\draw[->] (0,-1.9)--(0,1.7) node[above]{$w$};
\draw[thick,domain=0.2:7,smooth,variable=\t] plot ({\t},{0.9-0.45*\t+0.02*\t*\t});
\node[right] at (7,-1.27) {$\Mb$};
\foreach \p/\l in {3.4/y_k,5.6/x_{k+1}} {\draw (\p,0.06)--(\p,-0.06); \node[above] at (\p,0.05) {$\l$};}
\draw (1.6,0.06)--(1.6,-0.06); \node[below] at (1.6,-0.05) {$x_k$};
\draw[dotted] (3.4,0)--(3.4,-0.399);
\fill (3.4,-0.399) circle (1.8pt);
\node[below left,font=\small] at (3.4,-0.42) {$\bigl(y_k,-\tfrac1L\grad(y_k)\bigr)$};
\fill (1.6,1.15) circle (1.8pt);
\node[right,font=\small] at (1.7,1.2) {$(x_k,\,x_{k+1}-x_k)$};
\draw[<->] (1.6,0.25)--(1.6,1.1);
\node[left,font=\small] at (1.6,0.75) {$\zeta_k$};
\end{tikzpicture}
\caption{$\Mb$ is a graph over positions (schematic). The look-ahead $y_k$ is the base point of the velocity that the retraction consumes, so the step from $y_k$ lies on $\Mb$. The iterate's lift $(x_k,x_{k+1}-x_k)$ sits off the graph by the fibre offset $\zeta_k$.}
\end{figure}

The algorithm does not reside on $\Mb$ as a state. It reads the velocity at $y_k$ and consumes it at $y_k$, while the iterate is held off the graph by $\zeta_k$. If the offset were allowed to decay, as it does under propagation, the iterates would settle onto $\Mb$ and move by gradient flow. Reconstruction rebuilds the offset at every step, and the offset carries the acceleration.

\begin{table}[ht]
\centering
\begin{tabular}{@{}llll@{}}
\toprule
Object & Base point & Lift & On $\Mb$?\\\midrule
Look-ahead step & $y_k$ & $(y_k,x_{k+1}-y_k)$ & yes; fibre $-\frac1L\grad(y_k)$\\
Iterate step & $x_k$ & $(x_k,x_{k+1}-x_k)$ & no; fibre offset $\zeta_k$\\\bottomrule
\end{tabular}
\caption{The step is on the manifold; the iterate is not.}
\end{table}

\subsection{The look-ahead}\label{sec:look}

The look-ahead can also be read as a curvature probe.

\begin{lemma}[Exact probe identity]\label{lem:probe}
Let $f\in\Smu$ and $\delta\in\R^n$. Then $\grad(x+\delta)-\grad(x)=H\delta$ with $H=\int_0^1\Hs(x+\theta\delta)\,d\theta$, and $\mu I\preceq H\preceq LI$.
\end{lemma}

With $d_k=x_k-x_{k-1}$ and $H_k$ the averaged Hessian on $[x_k,y_k]$, the fibre offset \eqref{eq:zeta} is $\zeta_k=\beta(I-\frac1LH_k)d_k$, and comparing \eqref{eq:nag} with Heavy Ball under the same $(s,\beta)$ gives an exact identity.

\begin{lemma}[Commutator defect]\label{lem:comm}
Let $x^{\mathrm{HB}}_{k+1}=x_k+\beta d_k-s\grad(x_k)$ and $x^{\mathrm N}_{k+1}=y_k-s\grad(y_k)$ start from the same state. Then
\[
x^{\mathrm{HB}}_{k+1}=x^{\mathrm N}_{k+1}-s\,e_k,\qquad e_k=\grad(x_k)-\grad(y_k)=-\beta H_kd_k,\qquad \|e_k\|\le L\beta\|d_k\|.
\]
With $T_k(x)=x+\beta d_k$ and $G(x)=x-s\grad(x)$, Heavy Ball is $T_k\circ G$ and Nesterov's method is $G\circ T_k$.
\end{lemma}

In other words, Nesterov's step is Heavy Ball's step plus one step of exact discrete Hessian damping $-s\beta H_kd_k$. The look-ahead computes a matrix-free product of the averaged Hessian with the momentum.

The same term shows up in the modified equation.

\begin{proposition}[Modified equation, \cite{sdjs}]\label{prop:modeq}
Let $f\in C^3$ (a Lipschitz Hessian suffices). Consider the recursion \eqref{eq:step}--\eqref{eq:recon} with real-time step $h$, that is $x_{k+1}=y_k-h^2\grad(y_k)$, $y_k=x_k+\beta(x_k-x_{k-1})$, with $\beta=C(ch)$. A smooth curve $X$ with $X(kh)=x_k$ satisfies
\begin{equation}\label{eq:modeq}
\ddot X+2c\dot X+h\,\Hs(X)\dot X+(1+ch)\grad(X)=O(h^2).
\end{equation}
With $h=1/\sqrt L$ and $c=\sqrt\mu$ the left-hand side is (A).
\end{proposition}
\begin{proof}
Since $1-\beta=2ch/(1+ch)$, the recursion is
\[
(1+ch)(x_{k+1}-2x_k+x_{k-1})+2ch(x_k-x_{k-1})+(1+ch)h^2\grad(y_k)=0.
\]
At $t=kh$, $x_{k+1}-2x_k+x_{k-1}=h^2\ddot X+O(h^4)$, $x_k-x_{k-1}=h\dot X-\frac{h^2}2\ddot X+O(h^3)$ and $\grad(y_k)=\grad(X)+h\Hs(X)\dot X+O(h^2)$ (this is where $f\in C^3$ is used). Dividing by $h^2$, the two terms $ch\ddot X$ cancel and \eqref{eq:modeq} remains.
\end{proof}

\begin{remark}\label{rem:h}
Proposition~\ref{prop:modeq} is an expansion in small $h$, but at $h=1/\sqrt L$ we have $h^2L=1$, so at the stiff end of the spectrum the step is not small compared with the fastest time scale. Statements about (A), in particular Proposition~\ref{prop:specA}, are therefore statements about the ODE. The behaviour of the algorithm itself over the whole spectrum, the stiff end included, is given exactly by Proposition~\ref{prop:disc}. The same caveat applies to the high-resolution ODEs of \cite{sdjs}.
\end{remark}

The Hessian term in \eqref{eq:modeq} is produced by the look-ahead; Heavy Ball with the same parameters has the same low-resolution limit and no Hessian term (Theorem~\ref{thm:gauge}). The generating ODE is (B) and the followed ODE is (A).

\begin{corollary}[What survives from the design]\label{cor:survive}
Written as the double integrator \eqref{eq:di}, (A) has force
\[
u=\underbrace{-\frac1{\sqrt L}\Hs(x_1)x_2}_{u_{\mathrm{eq}}}-2\sqrt\mu\,x_2-(1+q)\grad(x_1).
\]
It contains the equivalent control of Theorem~\ref{thm:control} with its exact coefficient $b=1/\sqrt L$. The attracting law $-2\sqrt\mu(x_2+b\grad)$, whose force coefficient is $2q$, is replaced by friction plus the gradient force $(1+q)\grad$.
\end{corollary}

So Nesterov's method keeps the invariance-enforcing part of the NAIM design and replaces its attracting law by a near-Newtonian force. Since $1+q=2q+(1-q)$, reconstruction restores exactly the fraction $1-q$ of the Newtonian force that the design had removed. Because the attracting law is gone, $\Mb$ is not invariant under (A). In the dressed velocity $v=x'+\frac1L\grad$ on the iteration clock, (A) reads $v'=-2qv+\frac{q-1}L\grad$, so a trajectory started on $\Mb$ leaves it at the rate $\frac{q-1}L\grad$, which is of order one. What survives of the manifold is its equivalent control, acting as curvature-proportional damping.

The restored force is what makes (A) resonant, and this can be checked directly.

\begin{proposition}[Spectrum of (A)]\label{prop:specA}
On a quadratic, the mode $\lambda\in[\mu,L]$ of (A) has characteristic polynomial $p_\lambda(s)=s^2+(2\sqrt\mu+\lambda/\sqrt L)s+(1+q)\lambda$, and with $s=-\sqrt\mu+\sigma$,
\[
p_\lambda(-\sqrt\mu+\sigma)=\sigma^2+\frac{\lambda}{\sqrt L}\sigma+(\lambda-\mu).
\]
Hence every root has real part at most $-\sqrt\mu$, with equality only for the root $-\sqrt\mu$ at $\lambda=\mu$, where the roots are $-\sqrt\mu$ and $-(1+q)\sqrt\mu$. The mode $\lambda$ is oscillatory exactly when $\lambda^2/L-4\lambda+4\mu<0$, and then its roots have real part $-(\sqrt\mu+\lambda/2\sqrt L)$ and modulus $\sqrt{(1+q)\lambda}$. For $\kappa\ge5$ (a convenient sufficient condition; the argument below works for $\kappa\gtrsim4.68$) the stiffness ratio is $\varrho_A=\sqrt{(1+q)\kappa}$.
\end{proposition}
\begin{proof}
The shifted polynomial follows by expansion, using $\sqrt\mu\,\lambda/\sqrt L=q\lambda$. Its coefficients are non-negative for $\lambda\ge\mu$, so its roots have non-positive real part, and it has the root $\sigma=0$ only when $\lambda=\mu$. The discriminant of $p_\lambda$ is $\lambda^2/L-4\lambda+4\mu$. A real mode has $4\lambda\le4\mu+\lambda^2/L\le4\mu+\lambda$, so $\lambda\le4\mu/3$, and both its roots have modulus at most $2\sqrt\mu+\lambda/\sqrt L\le\sqrt\mu(2+4q/3)$. This is below $\sqrt{(1+q)L}=\sqrt\mu\sqrt{1+q}/q$ once $q(2+4q/3)\le\sqrt{1+q}$, which holds for $q\le1/\sqrt5$ (and, more precisely, for $q\lesssim0.462$). The mode $\lambda=L$ is then oscillatory with the largest modulus $\sqrt{(1+q)L}$, and the slowest rate is $\sqrt\mu$.
\end{proof}

The slowest rate of (A) is exactly the resonant rate $\sqrt\mu$ of Part~I, and the stiffness ratio is of order $\sqrt\kappa$. Whitening is now one-sided. The decay rate of a mode, $\sqrt\mu+\lambda/2\sqrt L$, grows with $\lambda$, so the equivalent control makes the stiff modes decay faster than the soft one and never slower. For $\kappa=100$ only the modes with $\lambda\le1.0025\,\mu$ are real; the rest of the spectrum oscillates.

\subsection{Discrete whitening on quadratics}

On a quadratic the discrete iteration shows the same resonance.

\begin{proposition}\label{prop:disc}
Let $f$ be quadratic with spectrum in $[\mu,L]$ and apply \eqref{eq:nag}. On the eigenvalue $\lambda$ the characteristic polynomial is
\[
r^2-(1+\beta)(1-\lambda/L)\,r+\beta(1-\lambda/L).
\]
At $\lambda=\mu$ it has the double root $r=1-q$ (a Jordan block, so this mode decays like $k(1-q)^k$). For $\mu<\lambda<L$ its roots are complex with $|r|^2=\beta(1-\lambda/L)<(1-q)^2$. At $\lambda=L$ both roots vanish. The spectral radius over $[\mu,L]$ is therefore $1-q$, attained only at $\lambda=\mu$.
\end{proposition}
\begin{proof}
The discriminant is $(1-\lambda/L)\bigl[(1+\beta)^2(1-\lambda/L)-4\beta\bigr]$. Since $4\beta/(1+\beta)^2=1-q^2=1-\mu/L$, the bracket is negative for $\lambda>\mu$ and zero at $\lambda=\mu$, where the double root is $\frac12(1+\beta)(1-q^2)=1-q$. For complex roots $|r|^2$ equals the constant term, and $\beta(1-\lambda/L)<\beta(1-q^2)=(1-q)^2$.
\end{proof}

This is the discrete counterpart of Propositions~\ref{prop:res} and~\ref{prop:specA}: critical damping at the floor, underdamping above it, and a contraction factor that the stiff modes never make worse than the soft one.

On the whole class the guarantee is of the same order but, as in Remark~\ref{rem:count}, it is counted differently. Nesterov's estimate-sequence argument \cite{nesterov04}, or an equivalent discrete Lyapunov function \cite{wrj,dst}, gives
\[
f(x_k)-f^\star\le(1-q)^k\Bigl(f(x_0)-f^\star+\frac\mu2\|x_0-x^\star\|^2\Bigr)\quad\text{on }\Fmu,
\]
so the function value contracts by $1-q$ per step and the distance to $x^\star$ by $(1-q)^{1/2}$. On quadratics Proposition~\ref{prop:disc} gives $1-q$ per step for the distance itself (up to a factor linear in $k$ from the double root). In both cases the number of steps is proportional to $\sqrt\kappa$. The certificate uses only the descent lemma, strong convexity and convexity, and it does not depend on the geometry above. The parameters the geometry forces are the ones the certificate needs (Appendix~\ref{app:whypade}).

\subsection{Why Heavy Ball does not accelerate}\label{sec:hb}

Heavy Ball and Nesterov's method share the momentum field, the gradient field, $\beta$ and $s$. They differ in one thing: Heavy Ball evaluates the gradient at $x_k$, Nesterov's method at $y_k$ (Lemma~\ref{lem:comm}). It is tempting to argue that Heavy Ball also has Hessian damping, since the bracket of Proposition~\ref{prop:brHB} contains $-\Hs v$ in its momentum channel. It does not, and the reason is a gauge effect.

A method produces positions only, and the velocity attached to them is a convention. We call a near-identity change of velocity $v\mapsto v+O(h)$ that leaves $x$ unchanged a \emph{gauge transformation}, and a term in the modified vector field a \emph{gauge term} if some gauge transformation removes it. Two maps conjugate by a gauge transformation produce the same positions, so the second-order equation satisfied by their positions is the same. Only terms that survive in that equation act on the dynamics.

\begin{theorem}[Gauge theorem]\label{thm:gauge}
Consider the look-ahead family
\[
y=x+\theta h\beta v,\qquad v^+=\beta v-h\grad(y),\qquad x^+=x+hv^+,
\]
with $\beta=C(ch)$, $\theta\in[0,1]$ ($\theta=0$ is Heavy Ball, $\theta=1$ Nesterov) and $f\in C^3$. Its modified vector field is $F_0+hF_1^\theta+O(h^2)$ with $F_0=(v,-2cv-\grad(x))$ and
\[
F_1^\theta=\Bigl(-\frac12\bigl(2cv+\grad(x)\bigr),\ -c\grad(x)+\frac12\Hs(x)v-\theta\Hs(x)v\Bigr).
\]
In the velocity $w=v-\frac h2(2cv+\grad(x))$, which equals $\dot x$ up to $O(h^2)$, the modified system is
\[
\dot x=w+O(h^2),\qquad \dot w=-2cw-(1+ch)\grad(x)-\theta h\Hs(x)w+O(h^2).
\]
\end{theorem}
\begin{proof}
Expand $\beta=1-2ch+2c^2h^2+O(h^3)$ and $\grad(y)=\grad(x)+\theta h\Hs(x)v+O(h^2)$. The map is
\[
v^+=v+h(-2cv-\grad)+h^2(2c^2v-\theta\Hs v)+O(h^3),\qquad x^+=x+hv+h^2(-2cv-\grad)+O(h^3).
\]
The time-$h$ flow of $F_0+hF_1$ is $\mathrm{id}+hF_0+h^2\bigl(F_1+\frac12DF_0\,F_0\bigr)+O(h^3)$, and
\[
DF_0\,F_0=\bigl(-2cv-\grad,\ -\Hs v+4c^2v+2c\grad\bigr).
\]
Matching the $h^2$ terms gives $F_1=F_1^\theta$. For the second claim, $\dot x=v+hF^\theta_{1,x}+O(h^2)=w+O(h^2)$, and
\[
\dot w=\dot v-\frac h2\bigl(2c\dot v+\Hs\dot x\bigr)=-2cv-\grad-\theta h\Hs v+2c^2hv+O(h^2),
\]
where the terms $\frac h2\Hs v$ and $ch\grad$ have cancelled. Substituting $v=(1+ch)w+\frac h2\grad+O(h^2)$ gives the stated equation.
\end{proof}

The term $\frac h2\Hs v$ appears in $F_1^\theta$ for every $\theta$, Heavy Ball included. It comes from the backward difference $v_k=(x_k-x_{k-1})/h$, which lags the true velocity by half a step. It has the anti-damping sign, and the gauge transformation $v\mapsto w$ removes it. The look-ahead term $-\theta h\Hs w$ survives, and at $\theta=1$ the position equation is \eqref{eq:modeq}.

Heavy Ball's modified equation thus contains no equivalent control, and Corollary~\ref{cor:survive} has no Heavy Ball analogue. Polyak's discrete tuning does realise exact discrete whitening on quadratics, with uniform modulus $(\sqrt\kappa-1)/(\sqrt\kappa+1)$ \cite{polyak}, but without the curvature-proportional damping it has no guarantee beyond quadratics. There is a function in $\Fmu$ on which Heavy Ball with Polyak's tuning fails to converge \cite{lrp}, and no choice of its two parameters gives an accelerated rate on the whole class $\Fmu$ \cite{gtd}. (The example of \cite{lrp} has a piecewise-linear gradient, so it belongs to $\Fmu$ and not to the $C^2$ class $\Smu$.)

Nor can Polyak's tuning be repaired by adding a little look-ahead. Its parameters $s=4/(\sqrt L+\sqrt\mu)^2$, $\beta_P=C(q)^2$ sit on the critical-damping boundary at both ends of the spectrum. On the mode $\lambda$ the look-ahead family has characteristic polynomial $r^2-\bigl[(1+\beta)-s\lambda(1+\theta\beta)\bigr]r+\beta(1-\theta s\lambda)$, and with Polyak's parameters its value at $r=-1$ on the stiffest mode is $(1-\sqrt{\beta_P})^2-2\theta\beta_PsL$. This is negative, and a root lies outside the unit disc, as soon as
\[
\theta>\frac{q^2}{2\beta_P}=\frac{(1+q)^2}{2\kappa(1-q)^2}.
\]
A look-ahead fraction of order $1/\kappa$ already destabilises Polyak's tuning. The look-ahead needs the descent-lemma step $s\le1/L$, which is the base-point condition of Section~\ref{sec:retract}. With Nesterov's step and momentum the picture reverses: the complex modes have $|r|^2=\beta(1-\theta\lambda/L)$, and the quadratic spectral radius falls from $\sqrt\beta$ at $\theta=0$ to $1-q$ at $\theta=1$.

Heavy Ball has resonance but neither dressing nor a base point. It keeps the gradient in the momentum channel at the wrong point, and the Hessian term in its commutator is bookkeeping.

\section{Conclusion}

\begin{table}[ht]
\centering
\renewcommand{\arraystretch}{1.2}
\begin{tabularx}{\textwidth}{@{}>{\raggedright}p{3.3cm}>{\raggedright}X>{\raggedright\arraybackslash}p{4.3cm}@{}}
\toprule
Ingredient & Role & Status\\\midrule
Resonance, $a=\sqrt\mu$ & source of speed (dynamic whitening) & forced by certificate and optimality\\
Dressing, $\sigma=b\grad$, $c=2ab$ & closes the momentum channel; gives $\Mb$ & forced by exact decoupling\\
Hessian damping $u_{\mathrm{eq}}$ & equivalent control of the gradient graph & forced by invariance\\
Attraction rate $\rho$ & normal rate of $\Mb$ & chosen ($\rho=2\sqrt\mu$)\\
Momentum coefficient $\beta=C(q)$ & $(1,1)$ Pad\'e step of the momentum channel & matches the certificate (Appendix~\ref{app:pade})\\
Reconstruction & gradient back in the momentum channel & forced by position-only storage with one gradient per iteration\\
Base point $y_k$ & step lies on $\Mb$; descent lemma applies & forced by retraction\\
Certificate & $f(x_k)-f^\star=O((1-q)^k)$ on $\Fmu$ & independent of the geometry\\\bottomrule
\end{tabularx}
\caption{What is forced and what is chosen.}
\end{table}

Nesterov's method for strongly convex functions is written in the coordinates of a normally attracting invariant manifold and runs on resonant dynamics. The manifold comes from a forced dressing, or equivalently from the unique feedback that makes the gradient-flow graph invariant; its equivalent control is Hessian damping. Exact invariance costs acceleration, so the algorithm cannot follow the manifold flow. It reconstructs its velocity from stored positions, as the kinematic constraint dictates under a budget of one gradient per iteration. This returns the gradient to the momentum channel and keeps the iterates off the manifold, and the gradient step is taken from the base point at which the gradient is evaluated. The resulting modified equation keeps the equivalent control and restores the Newtonian force. Its slowest rate is $\sqrt\mu$ and its stiffness ratio is $\sqrt{(1+q)\kappa}$, of order $\sqrt\kappa$ again.

The convex case, where a time-dependent dressing slope forces the friction $3/t$ and $k/(k+3)$ appears as the Cayley image of that friction at the mid-clock $t=k+\frac32$, follows the same three steps and will be reported separately.

\section*{Acknowledgment}
The authors used Claude (Anthropic) for editorial and verification assistance during the preparation of this manuscript. This included checking in-text citations; checking the numbering of equations, propositions and cross-references; comparing successive versions of the manuscript and suggesting references for statements that lacked citations. The theoretical framework, results, examples and figures are the authors' own. All suggested material was reviewed, verified and edited by the authors, who take full responsibility for the content of this publication.

\appendix
\section{The argument in brief}\label{app:gist}

This appendix gives the whole argument in brief, for a reader who wants the outline before the proofs. Section numbers point to the full statements.

\paragraph{1. What needs explaining.} Gradient descent on $f\in\Fmu$ needs about $\kappa$ steps because its step must be $1/L$ while progress along the softest direction is proportional to $\mu$. Nesterov's method \eqref{eq:nag} needs about $\sqrt\kappa$. To compare continuous-time models fairly we use the stiffness ratio $\varrho$ (largest modulus over slowest rate), which counts the iterations an explicit discretisation needs and does not change if time is rescaled. Gradient flow has $\varrho=\kappa$, and a flow is accelerated when $\varrho=O(\sqrt\kappa)$.

\paragraph{2. Resonance supplies the speed (Part I).} Add mass and friction $2a$ to the ball. An energy certificate valid on the whole class allows friction up to $a=\sqrt\mu$ (Theorem~\ref{thm:cert}), and on the hardest quadratic this value also gives the fastest decay (Proposition~\ref{prop:optfric}). At $a=\sqrt\mu$ every mode has real part $-\sqrt\mu$ and modulus $\sqrt\lambda$ (Proposition~\ref{prop:res}). The decay rate no longer depends on the curvature, which we call dynamic whitening, and the fastest motion scales as $\sqrt L$ rather than $L$. That square root is where $\sqrt\kappa$ comes from. The resulting equation is the Heavy Ball ODE.

\paragraph{3. The Heavy Ball ODE has the gradient in the wrong place.} An algorithm can only follow the flow by splitting it into pieces with explicit flows, at one gradient per step. In the Newtonian split the gradient is a kick on the velocity, and the two fields generate a bracket with components in both channels (Proposition~\ref{prop:brHB}). Neither channel is a closed subsystem, so the equation does not by itself say how to write a good algorithm.

\paragraph{4. Dressing moves the gradient to the position channel (Part II).} Measure velocity relative to the gradient-descent velocity, $v=\dot x+b\grad(x)$. Inside the Hessian-damped family \eqref{eq:family} the velocity then obeys pure friction, $\dot v=-2av$, if and only if the force coefficient is $c=2ab$ (Theorem~\ref{thm:dress}). Nothing is chosen here. The resulting equation (B) reads $\dot x=v-b\grad$, $\dot v=-2av$ in dressed coordinates: a closed linear momentum channel feeding a gradient channel.

\paragraph{5. The same equation is a sliding-mode design.} Ask instead for the feedback that makes the gradient-descent graph $\{\dot x+b\grad=0\}$ invariant and attracting for a double integrator. The answer is unique (Theorem~\ref{thm:control}): an equivalent control $-b\Hs\dot x$, which is Hessian-driven damping, plus an attracting law. The closed loop is again (B). So the Hessian damping is simply the effort needed to stay on a curved surface.

\paragraph{6. The manifold is slow (Proposition~\ref{prop:price}).} The graph $\Mb$ is a globally attracting NAIM on which the motion is exactly gradient flow. On quadratics (B) has real spectrum, and $\varrho_B\ge\kappa$ for every choice of gains. Exact invariance and acceleration are incompatible within the family. The manifold tells us how to write the algorithm but cannot be the dynamics it follows.

\paragraph{7. Reconstruction brings the speed back (Part III).} On the iteration clock (one time unit per step) the dressed system is $x'=v-\frac1L\grad$, $v'=-2qv$. Discretise it with a Cayley step for the momentum, which is the $(1,1)$ Pad\'e step and gives $\beta=C(q)$, and an Euler gradient step from the current point. The algorithm must then choose its next velocity. Propagating the dressed velocity, $v_{k+1}=\beta v_k$, gives a method that relaxes onto $\Mb$ and is unaccelerated. A method that stores only positions and spends one gradient per step can only measure $v_{k+1}=x_{k+1}-x_k$. With this choice the recursion is exactly Nesterov's method (Theorem~\ref{thm:recon} and Appendix~\ref{app:pade}), and the gradient re-enters the momentum channel.

\paragraph{8. The step lies on the manifold, the iterate does not.} The gradient step starts from the look-ahead $y_k$, where the gradient is evaluated, so $(y_k,x_{k+1}-y_k)$ lies on $\Mb$ and the descent lemma applies (Section~\ref{sec:retract}). The iterate's own lift is held off $\Mb$ by the offset $\zeta_k=\beta(I-H_k/L)v_k$, which reconstruction rebuilds at every step. Compared with Heavy Ball, the look-ahead adds one exact discrete Hessian-damping term $-s\beta H_kd_k$ (Lemma~\ref{lem:comm}).

\paragraph{9. What the algorithm actually follows.} The modified equation of Nesterov's method is (A): $\ddot x+2\sqrt\mu\,\dot x+\frac1{\sqrt L}\Hs\dot x+(1+q)\grad=0$ (Proposition~\ref{prop:modeq}). It keeps the equivalent control of the manifold design with its exact gain, drops the attracting law, and restores the fraction $1-q$ of Newton's force that the design removed (Corollary~\ref{cor:survive}). Its slowest rate is $\sqrt\mu$, stiff modes decay faster, and $\varrho_A=\sqrt{(1+q)\kappa}$ (Proposition~\ref{prop:specA}). The discrete iteration shows the same picture on quadratics with spectral radius $1-q$ (Proposition~\ref{prop:disc}). On the whole class the rate $(1-q)^k$ is Nesterov's own certificate. The geometry does not replace that proof; it explains where its parameters come from.

\paragraph{10. Why Heavy Ball falls short (Section~\ref{sec:hb}).} Heavy Ball uses the same two fields and the same $\beta$ and $s$, but evaluates the gradient at $x_k$. Its apparent Hessian term comes from the half-step lag of the backward-difference velocity and is removed by a change of velocity that leaves the positions unchanged (Theorem~\ref{thm:gauge}). What remains has no equivalent control, and without it there is no acceleration on the whole class. Heavy Ball has resonance but neither dressing nor a base point.

\paragraph{In one sentence.} Resonance makes acceleration possible, the NAIM obtained by dressing fixes how the algorithm is written, and reconstructing the velocity from positions keeps the iterates off that slow manifold so that the resonant dynamics, now with the manifold's Hessian damping, is what the algorithm actually runs.

\section{Derivation of \texorpdfstring{Theorem~\ref{thm:recon}}{the reconstruction theorem}: the momentum coefficient as a Pad\'e step}\label{app:pade}

Nesterov's method keeps a fraction $\beta$ of its previous step, and $\beta$ is close to one when the problem is badly conditioned. This appendix explains where that number comes from. In dressed coordinates the momentum is a velocity that decays at a fixed rate between gradient evaluations. Stepping that decay forward with the simplest rational approximation of the exponential gives $\beta$ exactly. The look-ahead point then follows from two further choices, one about how the position is moved and one about where the velocity comes from. We write out these steps, say which of them are forced, and check the resulting value of $\beta$ against the convergence certificate.

\subsection{The Pad\'e step gives \texorpdfstring{$\beta$}{beta}}

In the dressed coordinates $v=\dot x+b\grad(x)$ of Section~\ref{sec:dress}, with friction $2a=2\sqrt\mu$ and Hessian gain $b=1/\sqrt L$, the dynamics \eqref{eq:dressed} split exactly into
\[
\dot x=v-b\grad(x),\qquad\dot v=-2\sqrt\mu\,v.
\]
The second equation is the fibre (momentum) channel. It is closed and linear, and it never sees the gradient.

\begin{proposition}[Pad\'e step on the fibre]\label{prop:pade}
Over one step $h=1/\sqrt L$, the exact solution of $\dot v=-2\sqrt\mu\,v$ is $v(t+h)=e^{-2q}v(t)$. The $(1,1)$ Pad\'e approximant of $e^{-z}$ is $(1-z/2)/(1+z/2)$, and at $z=2q$ it gives
\[
v^+=\frac{1-q}{1+q}\,v=\beta v,\qquad
\beta=C(q)=\frac{\sqrt L-\sqrt\mu}{\sqrt L+\sqrt\mu}.
\]
\end{proposition}
\begin{proof}
The exponent is $2\sqrt\mu\,h=2\sqrt{\mu/L}=2q$. Writing $(1+b_1z)e^{-z}=a_0+a_1z+O(z^3)$ and matching coefficients gives $a_0=1$, $a_1=-\frac12$, $b_1=\frac12$. Substitute $z=2q$ and multiply numerator and denominator by $\sqrt L$.
\end{proof}

For a linear equation the $(1,1)$ Pad\'e step coincides with the trapezoidal rule, the implicit midpoint rule and the Cayley transform: all three give $v^+-v=-q(v^++v)$. On the iteration clock of Section~\ref{sec:clock} the same equation is $v'=-2qv$ with unit step, and its trapezoidal step is the momentum substep of Section~\ref{sec:recon}. The coefficient depends on $\mu$ and $L$ only through their ratio: $\mu$ enters through the friction $2\sqrt\mu$, and $L$ through the clock $h=1/\sqrt L$. The step is A-stable, with $0<\beta<1$ for every $q\in(0,1)$, so the discrete fibre decays whenever the continuous one does.

\subsection{From the Pad\'e step to the look-ahead}

The Pad\'e step fixes the new velocity. Two further conventions are needed before the look-ahead relation appears.

\paragraph{Convention 1: damp, then drift.} The momentum substep first damps the velocity and then advances the position for one unit of the iteration clock with the damped velocity:
\[
M_\beta:(x,v)\mapsto(x+\beta v,\ \beta v).
\]
Applied at $(x_k,v_k)$ it gives $y_k=x_k+\beta v_k$.

\begin{remark}\label{rem:trap}
This is a choice. Applying the trapezoidal rule to the drift as well would move the position to $x_k+\frac12(v_k+\beta v_k)=x_k+v_k/(1+q)$, since $(1+\beta)/2=1/(1+q)$. That is a different method.
\end{remark}

\paragraph{Convention 2: reconstruct the velocity.} The method stores positions only. At the start of step $k$ it sets
\[
v_k:=x_k-x_{k-1},
\]
and discards the velocity propagated by the fibre equation. With both conventions,
\begin{equation}\label{eq:lookahead}
y_k-x_k=\beta(x_k-x_{k-1}).
\end{equation}
The gradient substep $x_{k+1}=y_k-\frac1L\grad(y_k)$ then completes \eqref{eq:nag}. This proves Theorem~\ref{thm:recon}.

\begin{proposition}[Why reconstruction is needed]\label{prop:reconneed}
Without reconstruction the velocity obeys $v_{k+1}=\beta v_k$, so $v_k=\beta^kv_0$ independently of the iterates, and the method is gradient descent perturbed by a geometrically vanishing drift. With reconstruction,
\[
v_{k+1}=x_{k+1}-x_k=\beta v_k-\frac1L\grad(y_k),
\]
so the gradient displacement re-enters the velocity channel at every step.
\end{proposition}
\begin{proof}
The first statement is the Pad\'e step iterated. For the second, $x_{k+1}-x_k=(y_k-x_k)-\frac1L\grad(y_k)=\beta v_k-\frac1L\grad(y_k)$.
\end{proof}

The chain is therefore as follows. The Pad\'e step gives $\beta$. Damp-then-drift gives $y_k=x_k+\beta v_k$. Reconstruction gives $v_k=x_k-x_{k-1}$. Only after the third step does the momentum carry gradient information, and only then is the method accelerated.

\subsection{Why the Pad\'e value}\label{app:whypade}

The Pad\'e value and the exact exponential agree only through second order:
\[
\frac{1-q}{1+q}=1-2q+2q^2-2q^3+O(q^4),\qquad
e^{-2q}=1-2q+2q^2-\tfrac43q^3+O(q^4).
\]
The choice between them is settled by the convergence certificate rather than by the discretisation. The standard Lyapunov proof of the rate $(1-q)^k$ on $\Fmu$ (see \cite{wrj} and \cite[Section~4]{dst}) runs Nesterov's method in three-sequence form,
\[
y_k=\frac{x_k+qz_k}{1+q},\qquad x_{k+1}=y_k-\frac1L\grad(y_k),\qquad z_{k+1}=(1-q)z_k+qy_k-\frac q\mu\grad(y_k),
\]
and shows that the potential $\phi_k=f(x_k)-f^\star+\frac\mu2\|z_k-x^\star\|^2$ satisfies $\phi_{k+1}\le(1-q)\phi_k$. Eliminating the auxiliary sequence gives the prox-centre $z_k=x_k+\frac{1-q}q(x_k-x_{k-1})$. One checks directly that this expression is consistent with the $z$-update: substituting $z_k=\bigl((1+q)y_k-x_k\bigr)/q$ into the update gives $z_{k+1}=\frac1q x_{k+1}-\frac{1-q}q x_k$, using $\frac q\mu=\frac1{qL}$. Substituting $z_k$ into the look-ahead gives
\[
y_k=x_k+\frac{q}{1+q}\cdot\frac{1-q}{q}(x_k-x_{k-1})=x_k+\frac{1-q}{1+q}(x_k-x_{k-1}),
\]
which is the Pad\'e value. The convex weight $q/(1+q)$ in the look-ahead is what makes the cross terms cancel in that proof. Replacing $\beta$ by $e^{-2q}$ would put $y_k$ at a different point between $x_k$ and $z_k$, and the cancellation no longer goes through as written. So $\beta=C(q)$ is the coefficient the certificate is built on, and not merely a convenient approximation of the exponential.

\end{document}